\documentclass[pdflatex,sn-nature]{sn-jnl}

\usepackage{graphicx}
\usepackage{amsmath,amssymb,amsfonts}
\usepackage{bm}
\usepackage{hyperref}
\usepackage{multirow}

\unnumbered

\begin{document}

\title{Subfemtotesla Magnetometry with a Millimetre-Scale Levitated Ferromagnet at Room Temperature}

\author[1]{\fnm{Yuanji} \sur{Sheng}}
\equalcont{These authors contributed equally to this work.}
\author[1]{\fnm{Kenan} \sur{Tian}}
\equalcont{These authors contributed equally to this work.}
\author[1]{\fnm{Dingjiang} \sur{Long}}
\equalcont{These authors contributed equally to this work.}
\author[1]{\fnm{Yuxuan} \sur{Yao}}
\author[1]{\fnm{Ruoyu} \sur{Ding}}
\author[1]{\fnm{Lei} \sur{Wang}}
\author*[1]{\fnm{Peiran} \sur{Yin}}
\email{ypr@nju.edu.cn}
\author*[1]{\fnm{Pu} \sur{Huang}}
\email{hp@nju.edu.cn}

\affil*[1]{\orgdiv{National Laboratory of Solid State Microstructures and Department of Physics},
  \orgname{\href{https://ror.org/01rxvg760}{Nanjing University}},
  \orgaddress{\city{Nanjing}, \postcode{210093}, \country{China}}}

\abstract{

Ultrasensitive magnetometry provides powerful tools for probing fundamental physics and weak magnetic phenomena. More than two decades after atomic magnetometers first achieved subfemtotesla sensitivity at room temperature, levitated ferromagnets have emerged as a promising route to even higher magnetic-field sensitivity through their high density of aligned electron spins and ultralow mechanical dissipation—yet matching this benchmark experimentally at room temperature has remained elusive.
Here we demonstrate a room-temperature magnetometer using millimetre-scale diamagnetically levitated ferromagnet. By suppressing mechanical dissipation and environmental noise, we achieve a magnetic-field sensitivity of $0.84\,\mathrm{fT}/\sqrt{\mathrm{Hz}}$ at a librational resonance. We further explore the potential for direct detection of ultralight axion dark matter through its coupling to electron spins. Targeting a largely unexplored frequency regime for direct axion–electron dark-matter searches, we project a coupling reach of $|g_{ae}|=2.6\times10^{-9}$, accounting for the residual axion-wind response under magnetic shielding. Future cryogenic operation and bandwidth enhancement could extend the platform's capabilities for dark-matter searches and ultrasensitive magnetic characterization of materials at sub-millimetre scales.
}

\maketitle

Ultrasensitive magnetic-field measurements provide powerful tools for exploring fundamental physics~\cite{Jiang2024,Cong2025} and characterizing weak magnetic phenomena~\cite{Marchiori2021}. In particular, precision magnetometry enables laboratory searches for ultralight dark matter through its possible interactions with particle spins, offering access to physics beyond the Standard Model~\cite{Gramolin2020,Jiang2021,Wu2023,Lee2023,Gavilan2025,Heng2025,Kang2026}. The magnetometry also holds promise for characterizing magnetic properties of materials~\cite{Thiel2016,Zhang2025} and detecting weak biomagnetic signals, including those generated by the human brain and heart~\cite{Boto2018,Bison2009}. These applications motivate the development of increasingly sensitive magnetometers with versatile operating conditions and sensing geometries.

Various technologies have been developed for ultrasensitive magnetometry~\cite{Budker2007,Mitchell2020}. Optically pumped atomic magnetometers~\cite{Kominis2003,OPM-Ref1,Guo2026} and superconducting quantum interference devices (SQUIDs)~\cite{SQUID-Ref1,Storm2017} have achieved subfemtotesla sensitivity, while nitrogen-vacancy centres in diamond offer nanoscale spatial resolution~\cite{NV-Ref} and Bose--Einstein condensate magnetometers demonstrate exceptional energy resolution~\cite{BEC-Ref}. Levitated ferromagnets provide an alternative sensing platform, combining large magnetic moments from exchange-aligned electron spins with low mechanical dissipation enabled by contact-free levitation~\cite{JacksonKimball2016,MLFM-Ref,PreviousWork,Ji2026}. External magnetic fields exert torques on the levitated magnet, which are detected through its librational motion. Diamagnetic levitation further enables room-temperature operation, vector magnetometry, and robustness against static background fields. However, achieving sub-femtotesla sensitivity at room temperature remains challenging.

An especially compelling application of ultrasensitive magnetometry is the search for axions and axion-like particles (ALPs). Originally proposed to resolve the strong CP problem in quantum chromodynamics~\cite{Wilczek1978}, axions also provide a theoretically motivated dark matter candidate. Ultralight axion dark matter can form a coherently oscillating Galactic field whose derivative coupling to electron spins produces an effective pseudo-magnetic field, known as the axion wind \cite{AxionWindRef,Higgins2024,Kalia2024,Gao2025}. Direct searches have employed spin-polarized torsion pendulums, atomic comagnetometers, spin-resonance interferometry, and superconductor--spin hybrid magnetometers \cite{Terrano2019,Bloch2020,Crescini2023,Gavilan2025,Kang2026}. Nevertheless, the intermediate-frequency region, particularly from 100 Hz to a few kilohertz, remains largely unexplored by direct axion--electron dark-matter searches, motivating new spin-sensitive detectors for this frequency window.

In this work, we demonstrate a diamagnetically levitated ferromagnetic magnetometer~(DLFM) with subfemtotesla sensitivity using a millimetre-scale NdFeB magnet at room temperature. We minimize mechanical dissipation by optimizing the levitation position and suppressing eddy currents, while reducing environmental noise through magnetic shielding, vibration isolation and active temperature stabilization. At the 155.42 Hz librational resonance, we achieve a magnetic-field sensitivity of $0.84~\mathrm{fT}/\sqrt{\mathrm{Hz}}$, independently validated by angular-displacement and magnetic-field calibration. This performance places the sensor among the most sensitive room-temperature magnetometers with comparable millimetre-scale sensing dimensions. We further investigate its potential for direct axion dark matter detection by accounting for the spin and orbital contributions to the magnetic moment and the response of the surrounding magnetic shield. We project an axion--electron coupling reach of $|g_{ae}|=2.6\times10^{-9}$ for $10^4~\mathrm{s}$ of integration, demonstrating its potential for direct axion dark matter detection. Frequency tuning could extend the search range to 1--1000 Hz, offering access to a largely unexplored frequency window.

\begin{figure}[htbp]
    \centering
    \includegraphics[width=0.92\linewidth]{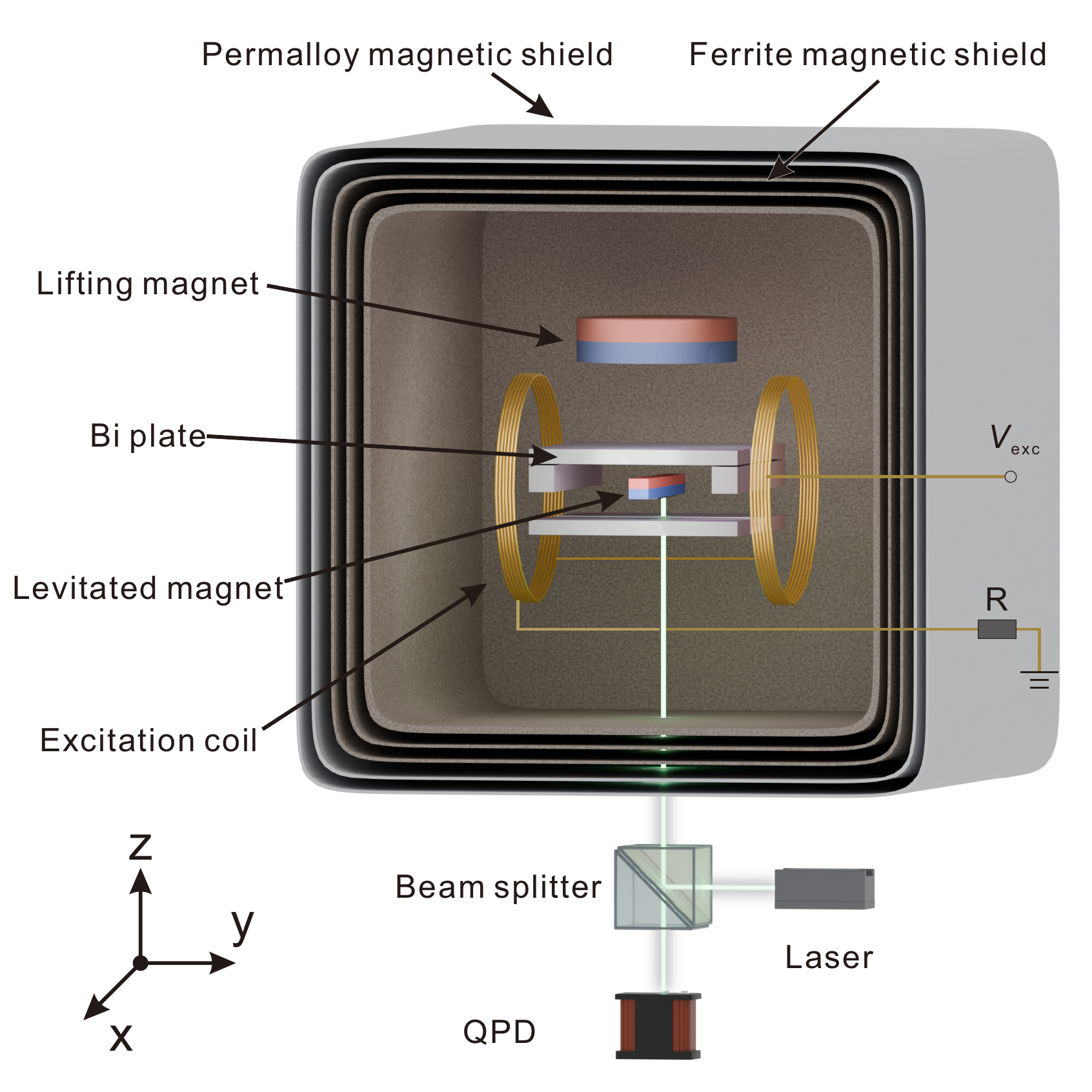}
    \caption{
    Schematic of the diamagnetically levitated ferromagnet magnetometer. A rectangular NdFeB magnet is levitated in a magnetic potential well formed by a lifting magnet and surrounding bismuth (Bi) plates. The Bi plates, made of bismuth microparticles and cetyl alcohol, provide a stable potential well for the levitated ferromagnet through diamagneic effect~\cite{PreviousWork}. Two permalloy shield layers attenuate external magnetic-field noise, while three ferrite shield layers provide additional shielding and suppress eddy currents induced in the permalloy layers. A pair of excitation coils are placed symmetrically on opposite sides of the sensor for calibration. A resistance $ R=10.28~\text{M}\Omega $ is connected in series with the coils to suppress thermal current noise. A 532-nm laser beam enters through small holes in the shields and is reflected by the silicon stripe beneath the levitated ferromagnet. After passing through a 0.38-m-long optical lever, the reflected light is then detected by a four-quadrant photodetector~(QPD).
    }
    \label{fig:1}
\end{figure}

The ferromagnetic sensor detects magnetic fields through the torque $\bm{\tau}=\bm{\mu}\times\bm{B}$, where $\bm{\mu}=\bm{M}V$ is the magnetic moment, $\bm{M}$ is the magnetization, and $V$ is the ferromagnet volume. A separate measurement of the remanence
of a magnet of the same material and grade is described in Methods
(\hyperref[meth:remanence]{Remanence measurement}).
A field of magnitude $B$ oriented to drive the measured librational mode produces a torque of magnitude $MVB$. For small angular displacements $\theta$ about equilibrium, the rotational motion obeys
\begin{equation}
I\ddot{\theta}+I\gamma\dot{\theta}+I\omega_0^2\theta
=\tau_{\mathrm{signal}}+\tau_{\mathrm{noise}},
\label{eq:motion}
\end{equation}
where $I$ is the moment of inertia about the rotation axis, $\omega_0$ is the frequency of librational mode, and $\gamma$ is the mechanical dissipation rate obtained from the ringdown measurement (see Methods,
\hyperref[meth:ringdown]{Ringdown measurements}).

We define the effective temperature of the librational mode as $T_{\mathrm{eff}}=I\omega_0^2\langle\theta^2\rangle/k_{\mathrm{B}}$, where $\langle\theta^2\rangle$ is the mean-square angular displacement of the mode and $k_{\mathrm{B}}$ is the Boltzmann constant. At thermal equilibrium, $T_{\text{eff}}$ equals the environment temperature T. The fluctuation-dissipation theorem gives the power spectral density (PSD) of thermal torque $S_{\tau\tau}=4\gamma I k_{\mathrm{B}}T$, yielding the magnetic-field sensitivity
\begin{equation}
\sqrt{S_{BB}}
=\sqrt{\frac{4\gamma I k_{\mathrm{B}}T}{M^2V^2}}.
\label{eq:thermal_sensitivity}
\end{equation}

Figure~\ref{fig:1} shows the experimental setup. The sensor is a rectangular NdFeB magnet approximately
$21.0\,\mathrm{mm}$ long, $1.0\,\mathrm{mm}$ wide and
$1.0\,\mathrm{mm}$ thick, levitated between two diamagnetic
bismuth (Bi) plates. A lifting magnet provides an upward force that largely balances gravity, and the Bi plates provide diamagnetic confinement. A central opening in the lower plate gives the optical beam access to the sensor. We apply a calibration field with a pair of excitation coils and use an optical lever to read out the sensor's libration about its longitudinal $x$ axis, following Ref.~\cite{PreviousWork}. Details of the optical readout are given in Methods
(\hyperref[meth:optical]{Optical readout calibration}).

The levitation assembly is enclosed by three inner layers of high-resistivity MnZn ferrite and two outer layers of high-permeability permalloy. The permalloy layers attenuate ambient magnetic fluctuations, while the highly resistive ferrite layers suppress thermal-current magnetic noise~\cite{Kornack2007} and reduce eddy-current damping by decoupling the sensor from the conducting permalloy. To reduce vibrations transmitted to the levitation assembly, we mount the apparatus on a two-stage spring-mass isolation system. We have improved the isolation platform used in our previous work~\cite{PreviousWork}, increasing its attenuation of external vibrations. The apparatus temperature is stabilized during long-duration recordings using a thermometer, a heater, and a proportional-integral-derivative controller. The monitored temperature was $ 303.14\pm0.03 $ K over the measurement period.

\begin{figure}[htbp]
    \centering
    \includegraphics[width=0.75\linewidth]{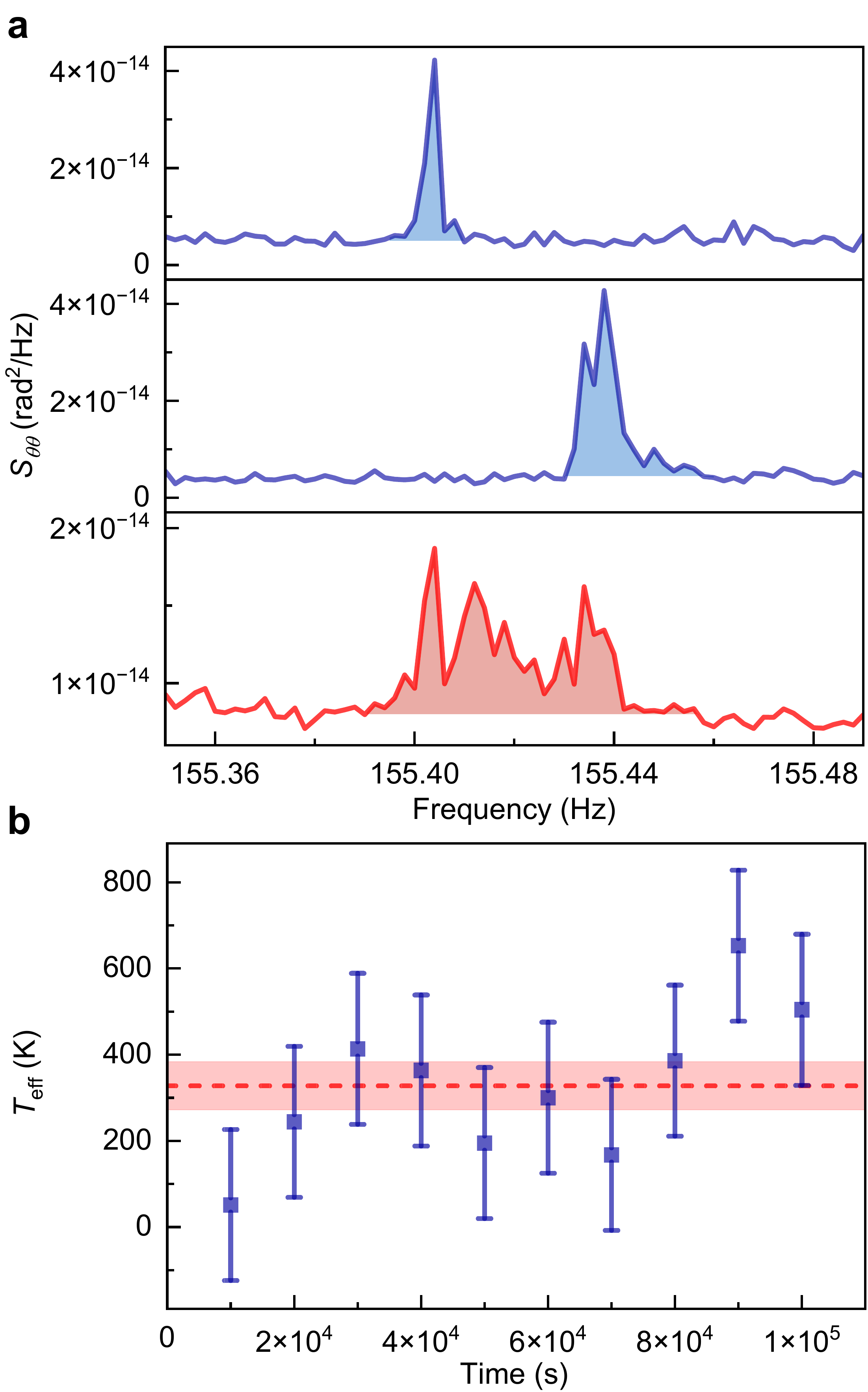}
    \caption{
    The calibration of the effective temperature. \textbf{a}, PSDs of the angular displacement measured in the absence of active driving. The two upper blue curves are the PSDs of two representative $10^4\,\mathrm{s}$ segments, each obtained by averaging 20 PSDs of $500\,\mathrm{s}$ sub-records; their resonance frequencies differ because of temperature drift during the measurement. The lower red curve is the average of the ten per-segment PSDs, i.e., the PSD of the full $10^5\,\mathrm{s}$ record (200 sub-records of $500\,\mathrm{s}$); it is broadened by the accumulated drift of the resonance frequency. Shaded areas indicate the baseline-subtracted resonance peaks used to extract the mean-square angular displacement $\langle\theta^2\rangle$. \textbf{b}, Effective temperature $T_{\mathrm{eff}}$. Blue dots: $T_{\mathrm{eff}}$ extracted from the ten $10^4\,\mathrm{s}$ segments, plotted at the end of each segment; error bars: standard deviation $\sigma$ of the ten values. Red dashed line: $T_{\mathrm{eff}}$ obtained from the full $10^5\,\mathrm{s}$ record, which coincides with the mean of the ten values; red band: standard error of the mean, $\sigma/\sqrt{10}$.}
    \label{fig:2}
\end{figure}

To determine the effective temperature of the librational mode and hence the magnetic-field sensitivity via Eq.~\eqref{eq:thermal_sensitivity}, the angular displacement of the sensor was recorded in the absence of active driving for a total of $10^5\,\mathrm{s}$.
The record was divided into ten segments of $10^4\,\mathrm{s}$, and for each segment the PSDs of 20
sub-records of $500\,\mathrm{s}$ were averaged, yielding ten per-segment averaged PSDs. The two upper blue curves in Fig.~\ref{fig:2}(a) show the PSDs of two representative segments; their resonance frequencies differ, which is attributed to temperature drift during the measurement. Averaging the ten per-segment PSDs yields the PSD of the full $10^5\,\mathrm{s}$ record, shown as the red curve in Fig.~\ref{fig:2}(a).

Fig.~\ref{fig:2}(b) shows the effective temperatures obtained from these PSDs. For each PSD, integrating the baseline-subtracted PSD over the resonance yields the mean-square angular displacement $\langle\theta^2\rangle$, from which $T_{\mathrm{eff}}=I\omega_0^2\langle\theta^2\rangle/k_{\mathrm{B}}$ is obtained. The ten per-segment $T_{\mathrm{eff}}$ values are plotted as blue dots, with error bars denoting their standard deviation $\sigma$. The red dashed line is the value obtained from the full $10^5\,\mathrm{s}$ record, and the red band represents the standard error of the mean (SEM), $\sigma/\sqrt{10}$. 
The mean effective temperature is $ 328 $ K, consistent with the monitored environmental temperature of $303.14\,\mathrm{K}$ within the SEM 56 K, indicating that the librational mode is in thermal equilibrium with the environment.

Substituting the mean effective temperature into Eq.~\eqref{eq:thermal_sensitivity} yields a magnetic-field sensitivity of $\sqrt{S_{BB}} =0.84\pm0.11~\mathrm{fT}/\sqrt{\mathrm{Hz}} $ at the librational resonance, consistent with the thermal-noise-limited sensitivity. The total uncertainty of \(0.11\,\mathrm{fT}/\sqrt{\mathrm{Hz}}\) consists of a
statistical component of \(0.08\,\mathrm{fT}/\sqrt{\mathrm{Hz}}\) which is the
SEM over ten \(10^4\)-s segments and a
systematic component of \(0.08\,\mathrm{fT}/\sqrt{\mathrm{Hz}}\) dominated by the
uncertainties from \(M\), \(I\), \(h\), \(V\)
and \(\gamma\).
As a cross-check of the magnetic-field calibration, a broadband magnetic field was applied with the excitation coils. The magnetic field inferred from the measured angular-displacement spectrum agrees well with that calculated from the coil current and finite-element simulations. Details of the applied-field calibration are given in Methods
(\hyperref[meth:field]{Magnetic-field calibration}).

\begin{figure}[htbp]
\centering
\includegraphics[width=0.82\linewidth]{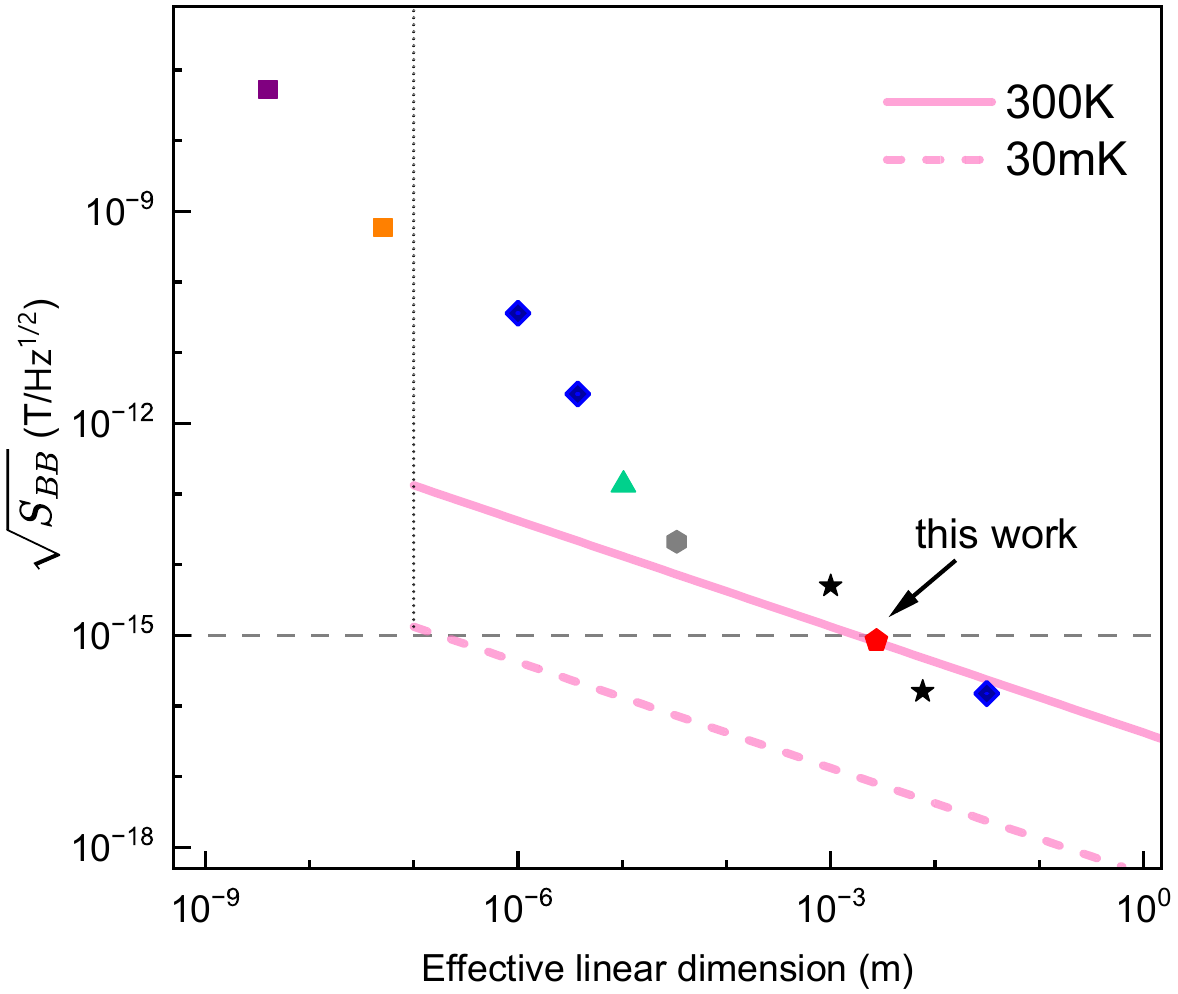}
\caption{
Magnetic-field sensitivity \(\sqrt{S_{BB}}\) of different magnetometer technologies as a function of the effective linear dimension of the sensing region. The effective linear dimension is defined as \(l_{\mathrm{eff}}=\sqrt{A}\) for planar sensors and \(l_{\mathrm{eff}}=V^{1/3}\) for volumetric sensors, where \(A\) and \(V\) are the area and volume of the sensing region. For point-like sensors, we assign an effective volume equal to that of a sphere whose radius is the minimum source--detector distance and take \(l_{\mathrm{eff}}\) as its cube root. Sensitivities reported in units of magnetic dipole moment are converted to field units using the reported sample distance. These conventions follow Ref.~\cite{Mitchell2020}. Except for the radio-frequency nitrogen-vacancy sensor, each point represents the lowest noise level reported for that device below \(1\,\mathrm{kHz}\). Markers: purple square, radio-frequency nitrogen-vacancy centre in diamond~\cite{RFNVD-ref}; orange square, nitrogen-vacancy centre in diamond~\cite{NV-Ref}; blue diamond, superconducting quantum interference devices~\cite{SQUID-Ref1,SQUID-ref2,SQUID-ref3}; green triangle, Bose--Einstein condensate~\cite{BEC-Ref}; grey hexagon, superconducting levitated ferromagnetic magnetometer~\cite{MLFM-Ref}; black star, optically pumped magnetometers~\cite{OPM-Ref1,OPM-ref2}; red pentagon, the diamagnetically levitated ferromagnetic magnetometer (DLFM) reported in this work, operating at room temperature with a sensitivity of \(0.84\,\mathrm{fT}/\sqrt{\mathrm{Hz}}\). Solid and dashed pink lines: calculated thermal-noise-limited sensitivity of the DLFM at \(300\,\mathrm{K}\) and \(30\,\mathrm{mK}\), respectively. The horizontal dashed line marks \(1\,\mathrm{fT}/\sqrt{\mathrm{Hz}}\); the vertical dotted line marks the lower size limit of the DLFM.
}
\label{fig:3}
\end{figure}

Figure~\ref{fig:3} shows the magnetic-field sensitivity $\sqrt{S_{BB}}$ of different magnetometer technologies vurse the effective linear dimension $l_{\mathrm{eff}}$~\cite{RFNVD-ref,NV-Ref,SQUID-Ref1, SQUID-ref2,SQUID-ref3,BEC-Ref,MLFM-Ref,OPM-Ref1,OPM-ref2}. Our sensor reaches $\sqrt{S_{BB}}=0.84\,\mathrm{fT}/\sqrt{\mathrm{Hz}}$ at room temperature, which is the best magnetic-field sensitivity at the scale of $l_{\mathrm{eff}}=2.76\,\mathrm{mm}$. The only sensors with a lower $\sqrt{S_{BB}}$ than our sensor are superconducting quantum interference devices operating at cryogenic temperatures and optically pumped magnetometers operating in the spin-exchange relaxation-free regime, which requires a near-zero magnetic field. Our sensor achieves subfemtotesla sensitivity at room temperature and in the presence of a static bias field. By proportionally scaling the sensor, we obtain the projected magnetic-field sensitivity of our system at \(300\,\mathrm{K}\) and \(30\,\mathrm{mK}\) while keeping the dissipation rate $\gamma$ constant.

\begin{figure}[htbp]
    \centering
    \includegraphics[width=\linewidth]{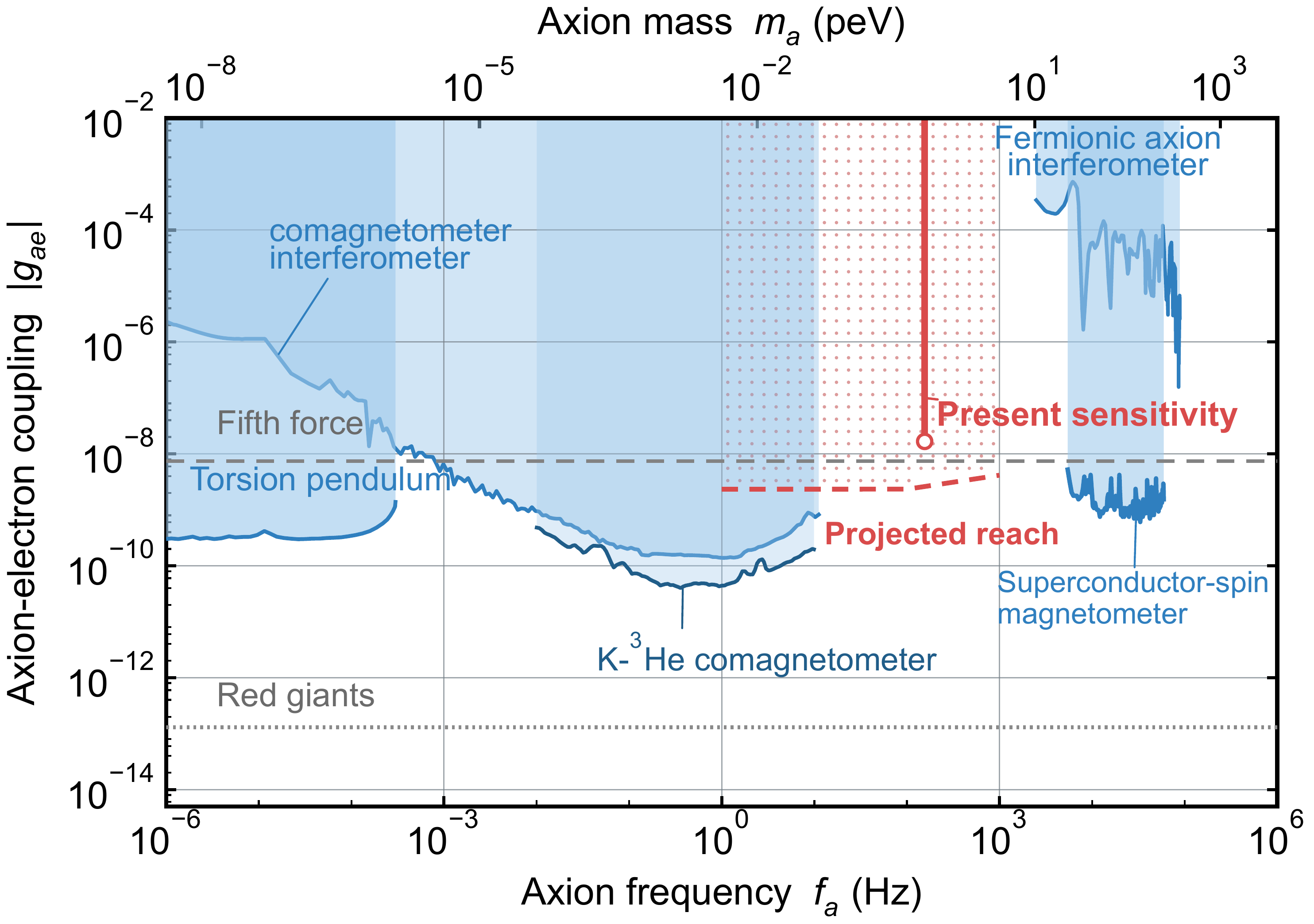}

    \caption{
    Constraints on the axion--electron coupling
    $|g_{\mathrm{ae}}|$ as a function of axion frequency
    $f_a$, with the corresponding axion mass $m_a$
    shown on the upper axis.
    The blue curves represent existing experimental
    constraints from torsion-pendulum searches
    ~\cite{Terrano2019},
    $\mathrm{K}\text{-}^{3}\mathrm{He}$ comagnetometer~\cite{Lee2023},comagnetometer interferometer~\cite{Gavilan2025},
    fermionic axion interferometers~\cite{Crescini2023},
    and superconductor--spin hybrid magnetometers~\cite{Kang2026}.
    The grey dashed and dotted lines indicate
    constraints from fifth-force searches~\cite{Terrano2015} and red-giant observations~\cite{Capozzi2020}, respectively.
    The present magnetic-field sensitivity is estimated from the measured angular-displacement PSD over a
    $2000\,\mathrm{s}$ observation window centred at
    $155.42\,\mathrm{Hz}$, incorporating the numerically
    evaluated reduction in the axion wind signal
    response due to resonance-frequency drift.
    The red dashed curve shows the potential reach
    over 1--1000 Hz, assuming a magnetic-field noise
    floor of $0.84\,\mathrm{fT}/\sqrt{\mathrm{Hz}}$
    and an integration time of $10^4\,\mathrm{s}$
    at each frequency, with the finite axion
    coherence time taken into account.
    }
    \label{fig:4}
\end{figure}

Ultralight axions and axion-like particles are well-motivated dark matter candidates that can form a coherently oscillating classical field. Through axion--electron coupling, this field exerts a torque on the polarized electron spins of a diamagnetically levitated NdFeB magnet, which is converted into a measurable mechanical response through spin-lattice coupling. The axion wind acts as an effective oscillating field $\bm{B}_a$ on the spin contribution $\bm{\mu}_S$ to the magnetic moment. An important feature of NdFeB is that approximately $21\%$ of its total magnetic moment originates from electron orbital angular momentum, while the remaining $79\%$ arises from electron spin. Since the axion wind couples directly to electron spin rather than orbital angular momentum, these two contributions respond differently to magnetic shielding~\cite{JacksonKimball2016, Gavilan2025,Gao2025}. In the limiting case where a spin-responsive magnetic shield generates an ordinary compensating field $\mathbf{B}_{\mathrm{ind}}\simeq-\mathbf{B}_a$, the resulting torque is
\begin{equation}
\begin{split}
    \boldsymbol{\tau}_a &=\boldsymbol{\mu}_S\times\mathbf{B}_a+(\boldsymbol{\mu}_S+\boldsymbol{\mu}_L)\times\mathbf{B}_{\mathrm{ind}}\\
    &\simeq-\boldsymbol{\mu}_L\times\mathbf{B}_a.
\end{split}
\end{equation}
Consequently, a finite response corresponding to approximately $21\%$ of the total magnetic-moment normalization survives even in this strong-compensation limit.

Assuming that axions constitute the entire local dark matter density, and accounting for the axion coherence time and a single-axis measurement, our demonstrated magnetic-field sensitivity of $0.84\,\mathrm{fT}/\sqrt{\mathrm{Hz}}$ yields a projected coupling sensitivity of $g_{ae}= 2.6\times10^{-9}$ near $155.42\,\mathrm{Hz}$, with an integration time of $10^4\,\mathrm{s}$ (see Methods,
\hyperref[meth:axion]{Axion sensitivity}). Figure~\ref{fig:4} compares our projected
axion--electron coupling sensitivity with existing
constraints. Previous direct searches using
spin-polarized torsion pendulums~\cite{Terrano2019},
$\mathrm{K}\text{-}^{3}\mathrm{He}$ comagnetometer~\cite{Lee2023},comagnetometer interferometer~\cite{Gavilan2025},
and fermionic axion interferometers~\cite{Crescini2023},
together with recent superconductor--spin hybrid
magnetometers~\cite{Kang2026}, have primarily
explored other frequency regions.
The intermediate-frequency range, particularly
from $100\,\mathrm{Hz}$ to a few kilohertz,
thus remains comparatively unexplored.
Although fifth-force experiments provide stringent
constraints through axion-mediated electron
spin--spin interactions~\cite{Terrano2015},
they probe virtual-boson exchange rather than
the oscillating Galactic dark matter field.
In contrast, our sensor is directly sensitive
to the axion-wind torque, offering a complementary
approach to dark matter detection.

The red dot indicates the sensitivity $|g_{\mathrm{ae}}|=1.7\times10^{-8}$ estimated from the measured angular-displacement PSD in a $2000\,\mathrm{s}$ observation window, at an axion frequency of $155.42\,\mathrm{Hz}$. We approximate the observed resonance-frequency drift over this window as linear and numerically simulate the response of the sensor to a monochromatic axion signal, including thermal and readout noise.
By tuning the mechanical resonance, the search could potentially be extended over $1$-$1000\,\mathrm{Hz}$. The dashed red curve illustrates the projected reach assuming a magnetic-field sensitivity of $0.84\,\mathrm{fT}/\sqrt{\mathrm{Hz}}$ and $10^4\,\mathrm{s}$ of integration at each frequency. This offers a promising route to exploring the largely unprobed intermediate-frequency window.

In summary, we demonstrate room-temperature, thermal-noise-limited magnetometry with subfemtotesla sensitivity using a millimetre-scale diamagnetically levitated ferromagnet. Our results establish levitated ferromagnets as a promising platform for ultrasensitive magnetometry and open a new experimental avenue for direct searches for ultralight axion dark matter through the axion--electron coupling. The passive, contact-free levitation mechanism is well suited to cryogenic operation, which could further improve magnetic-field sensitivity with advances in low-temperature vibration isolation and magnetic shielding~\cite{Vinante2021}. Improved displacement readout and bandwidth-enhancement techniques could enable broadband magnetometry, particularly for dark-matter searches. These advances could also open new opportunities for ultrasensitive magnetic characterization of materials at sub-millimetre scales and for biomagnetic sensing~\cite{Zhang2025}.

\section{Methods}\label{sec:methods}

\subsection{Optical readout calibration}
\label{meth:optical}

To characterize the rotation angle of the sensor, light reflected from the silicon strip beneath the sensor was detected using a four-quadrant photodetector~\cite{PreviousWork}. Since the sensor is much smaller than the optical lever length, the rotation angle $ \theta $ is related to the displacement $ \ell $ of the reflected spot from its equilibrium position by $ \theta=\ell/2h $, where h is the distance between the photodetector and the sensor and $\ell^2=x^2+y^2 $, with $ x $ and $ y $ being the spot-displacement components in the detector plane.

By moving the photodetector with a translation stage, the relationship between the position of the reflected light spot and the differential output voltages $ V_{\text{diff},x} $ and $ V_{\text{diff},y} $ of the four-quadrant photodetector is obtained, as shown in Extended Data Fig.~\ref{fig:ed_optical}.
The linear response range of  $ V_{\text{diff},x} $ and $ V_{\text{diff},y} $ to displacement $ x $ and $ y $ are both 0.2 mm. For the sensor operating at resonance frequency around $ \omega_0/2\pi=155.42 $ Hz in this experiment, this range corresponds to an angular variation of $ 2.63\times10^{-4} $ rad, which is four orders of magnitude larger than the thermal fluctuations  $ \sqrt{k_{\mathrm{B}} T/(I\omega_0^2)}=1.26\times10^{-8} $ rad at room temperature. Linear fitting yields the response coefficients $ dV_{\text{diff},x}/dx=1445\pm 13 $ V/m with $ R^2=0.999 $ and $ dV_{\text{diff},y}/dy=1749\pm 17 $ V/m with $ R^2=0.999 $. Consequently, the PSD of the rotational angles of the sersor is
\begin{equation}
	S_{\theta\theta}=\frac{S_{VV}^x}{(dV_{\text{diff},x}/dx)^2\cdot(2 h)^2}+\frac{S_{VV}^y}{(dV_{\text{diff},y}/dy)^2\cdot(2 h)^2},
\end{equation}
where $ S_{VV}^x $ and $ S_{VV}^y $ are the power spectral densities of the $ x $ and $ y $ direction differential photovoltage signals, respectively, output by the four-quadrant photodetector. Notably, because the long axis of the sensor is nearly parallel to the x-axis in this experiment, the rotation about this axis is primarily reflected in the $ y $ direction differential photovoltage signal $ V_\text{diff},y $.

\subsection{Ringdown measurements}
\label{meth:ringdown}

As shown by Eq.~\eqref{eq:thermal_sensitivity}, the magnetic-field sensitivity of the levitated ferromagnetic sensor is closely related to its mechanical dissipation rate $\gamma=1/\tau_E$, where $\tau_E$ is the energy decay time. In order to improve the magnetic-field sensitivity in this work, several measures were taken to increase $\tau_E$, including the use of metallic Bi powder prepared by a fluidized-bed process as the diamagnetic plate material and a high-resistivity ferrite magnetic shield to reduce eddy currents in external permalloy. 

The decay time also depends on the sensor–plate distance: it decreases as the sensor closely approaches the Bi plates and is nearly independent of distance at larger separations. This is consistent with eddy-current dissipation in the Bi plates dominating at short distances, although other mechanisms, such as electrostatic effects, may contribute. In the present experiment, the levitation height was adjusted via the sensor temperature so that the sensor remained centred between the two Bi plates, where the decay time is insensitive to small height variations.

Extended Data Fig.~\ref{fig:ed_ringdown} shows the ringdown measurement of the sensor at the centre between the two plates. The red points show the average rotational kinetic energy during the decay, obtained from $E=\frac{1}{2}I\omega_0^2\int S_{\theta\theta}(f)\,\mathrm{d}f$. The red curve is an exponential fit, $E(t)=E_0\exp(-t/\tau_E)$. The fit gives $\tau_E=1075\,\mathrm{s}$, i.e., $\gamma=1/\tau_E=9.3\times10^{-4}\,\mathrm{s^{-1}}$, and a corresponding quality factor $Q=\omega_0\tau_E=1.05\times10^{6}$.

\subsection{Magnetic-field calibration}
\label{meth:field}

We calibrate the sensor by applying a well-defined magnetic field to the sensor. The two coils (radius $30\,\mathrm{mm}$, 100 turns each) are connected in series and placed symmetrically on opposite sides of the sensor, each at a distance of $25\,\mathrm{mm}$. To cover the frequency drift of the sensor (Fig.~\ref{fig:2}) and to suppress thermal current noise, the coils are connected in series with a $10.28\,\mathrm{M\Omega}$ resistor and driven by a broadband voltage signal spanning $152$--$162\,\mathrm{Hz}$. The applied voltage signal has a PSD of $2.10\times10^{-8}\,\mathrm{V^2/Hz}$, corresponding to a current PSD of $S_{ii}=1.99\times10^{-22}\,\mathrm{A^2/Hz}$. This is five orders of magnitude larger than the Johnson--Nyquist current noise $S_{ii}^{\text{th}}=4k_{\mathrm{B}}T/R=1.63\times10^{-27}\,\mathrm{A^2/Hz}$ at room temperature $T=303.14\,\mathrm{K}$, which is therefore negligible.

To relate the coil current to the magnetic field it produces at the sensor, we performed finite-element simulations, which show that the current $i$ and the spatially averaged field magnitude $B$ at the sensor satisfy $\mathrm{d}B/\mathrm{d}i=1.94\times10^{-3}\,\mathrm{T/A}$. The resulting theoretical amplitude spectral density of the calibration field at the sensor is $ \sqrt{S_{BB}^{\mathrm{theory}}}=\sqrt{S_{ii}(dB/di)^2}=27.3\,\mathrm{fT}/\sqrt{\mathrm{Hz}} $.

Extended Data Fig.~\ref{fig:ed_field} shows the measured PSDs with the excitation field off (red) and on (blue). For each measurement, we divide the $1.0\times10^{5}\,\mathrm{s}$ data set into 200 segments of $500\,\mathrm{s}$, calculate the PSD of each segment, and average the resulting spectra. The mean-square angular displacement during calibration is obtained by integrating the angular displacement PSD measured with the excitation field on:
\begin{equation}
\langle\theta^{2}\rangle_{\mathrm{on}}
=
\int_{\mathcal{B}}
S_{\theta\theta,\mathrm{on}}(f)\,\mathrm{d}f,
\end{equation}
where $\mathcal{B}$ denotes the integration range around the resonance frequency. The background contribution is negligible compared with the excitation-induced response and is therefore not subtracted.

Assuming that the excitation-field PSD is approximately constant over the sensor's response band, its experimental value is
\begin{equation}
\label{eq:calibration_field_psd}
S_{BB}^{\text{exp}} = \frac{I^{2}}{M^{2}V^{2}} \frac{ \langle\theta^{2}\rangle_{\mathrm{on}} }{ \displaystyle \int_{\mathcal{B}_{\omega}} \frac{\mathrm{d}\omega}{2\pi} \frac{1}{ (\omega_{0}^{2}-\omega^{2})^{2} +\gamma^{2}\omega^{2} } }.
\end{equation}

Here, $\mathcal{B}_{\omega}$ is the angular-frequency integration range, $I$ is the moment of inertia, $MV$ is the magnetic moment of the sensor, $\omega_{0}$ is its resonance angular frequency, and $\gamma$ is the mechanical dissipation rate.
Using Eq.~\eqref{eq:calibration_field_psd}, we obtain $\sqrt{S_{BB}^{\mathrm{exp}}}=30.5\pm3.9\,\mathrm{fT}/\sqrt{\mathrm{Hz}}$, slightly higher than the theoretical value of $27.3\,\mathrm{fT}/\sqrt{\mathrm{Hz}}$, which we attribute to the enhancement of the coil-generated field by the magnetic shield.

\subsection{Remanence measurement}
\label{meth:remanence}

To determine the magnetization $M$ (and hence the remanence $B_r=\mu_0 M$) of the magnet material used in the main experiment, we measured a smaller magnet of the same batch, material, and grade ($1\times1\times8\,\mathrm{mm}$) in a separate levitation apparatus. As shown in Extended Data Fig.~\ref{fig:appB_apparatus}, two coaxial coils ($N=50$ and \(51\), $R=126\,\mathrm{mm}$, $d=264\,\mathrm{mm}$) apply a calibrated magnetic field $B\parallel y$, perpendicular to the magnetization $M\parallel z$. The field exerts a torque $\tau=MVB$ about $x$, twisting the magnet by $\theta$. At equilibrium, $I\omega_0^2\theta=MVB$, so $M=I\omega_0^2\theta/(VB)$, where $I$ is the moment of inertia about $x$, $\omega_0=2\pi f_0$, and $V$ is the magnet volume. The torsion angle is measured with a four-quadrant photodetector, as described in Methods~(\hyperref[meth:optical]{Optical readout calibration}). From the linear fit of $\theta$ versus $B$, with $B$ obtained from finite-element simulations of the coil field, we obtain $\theta/B=(4.69~\pm~0.40)\times10^{2}\,\mathrm{rad/T}$, giving $M=(1.20~\pm~0.10)\times10^{6}\,\mathrm{A/m}$ and $B_r=1.51\pm0.13\,\mathrm{T}$. The resonance frequency of this smaller magnet is $f_0=228.8\,\mathrm{Hz}$, different from that of the main sensor ($155.42\,\mathrm{Hz}$) because a different lifting magnet is used.

\subsection{Axion sensitivity}
\label{meth:axion}

Assuming that axions constitute the entire local dark matter density, the derivative axion–electron interaction produces an oscillating effective pseudo-magnetic field, commonly referred to as the axion wind. Its characteristic amplitude can be expressed as \(B_a \simeq 4.19\times10^{-18}\,\mathrm{T}\,(g_{ae}/10^{-10})\), assuming a local dark matter density of \(\rho_{\mathrm{DM}}=0.4\,\mathrm{GeV/cm^3}\) and a characteristic axion velocity of \(v_a=10^{-3} c\), where 
$ c $ is the speed of light in vacuum. The axion wind couples directly to the electron spin magnetic moment, whereas an ordinary magnetic field couples to both spin and orbital magnetic moments. In the idealized strong-compensation limit of magnetic shielding, the spin-dependent torque is nearly canceled by the induced ordinary magnetic field, leaving a residual torque associated with the orbital magnetic moment. For NdFeB, the orbital contribution accounts for approximately $21\%$ of the total magnetic moment. Accordingly, the effective axion-induced field amplitude, expressed in terms of the ordinary magnetic-field calibration of our sensor, is multiplied by a factor \(\eta=0.21\).

To estimate the projected coupling sensitivity, we use the experimentally demonstrated one-sided magnetic-field amplitude spectral density \(\sqrt{S_{BB}}=0.84\,\mathrm{fT}/\sqrt{\mathrm{Hz}}\) at \(f_a=155.42\,\mathrm{Hz}\), assuming an integration time of \(t=10^4\,\mathrm{s}\) and negligible resonance-frequency drift. The finite coherence time of the axion field is approximated by \(\tau_a\simeq10^4\,\mathrm{s}\,(100\,\mathrm{Hz}/f_a)\), giving \(\tau_a\simeq6.44\times10^3\,\mathrm{s}\). Following the incoherent-integration approximation for \(t>\tau_a\), the effective integration time is \(t_{\mathrm{eff}}=\sqrt{t\tau_a}\simeq8.02\times10^3\,\mathrm{s}\). Since our sensor measures only one component of the axion-wind field, we additionally apply a direction-averaged signal-power factor of \(1/3\), without explicitly modeling the modulation arising from Earth's rotation. For the adopted one-sided PSD convention, the signal contribution at the axion frequency is estimated as \(S_{\mathrm{sig}}\simeq\eta^2 B_a^2t_{\mathrm{eff}}/6\), where the factor \(1/2\) arises from the PSD of a sinusoidal signal and the additional factor \(1/3\) accounts for directional averaging. Requiring a signal-to-noise power ratio of unity, \( S_{\mathrm{sig}}/S_{BB}=1 \), yields

\[
g_{ae,\min}=
10^{-10}
\frac{\sqrt{6}\,\sqrt{S_{BB}}}
{\eta\,(4.19\times10^{-18}\,\mathrm{T})\sqrt{t_{\mathrm{eff}}}}
\simeq2.6\times10^{-9}.
\]

The axion detection sensitivity indicated by the red dot in Fig.~\ref{fig:4}, is calculated from measured angular-displacement PSD of a $2000\,\mathrm{s}$ observation
window. The sensitivity is defined by a signal-to-noise power ratio of unity at the selected axion frequency. To evaluate the influence of resonance-frequency drift on axion dark matter detection, we numerically simulate the driven librational motion of the levitated ferromagnet, including thermal torque noise and optical readout noise. Based on the observed frequency variation from $155.404\,\mathrm{Hz}$ to $155.438\,\mathrm{Hz}$ over $10^5\,\mathrm{s}$, we assume a linear drift,

\[
f_0(t)=155.404\,\mathrm{Hz}
+\left(3.4\times10^{-7}\,\mathrm{Hz\,s^{-1}}\right)t,
\]
where $t$ is in seconds. The sensor dynamics are described by

\[
I\ddot{\theta}+I\gamma\dot{\theta}
+I[2\pi f_0(t)]^2\theta
=\mu B_a\cos(2\pi f_at)+\tau_{\mathrm{th}}(t),
\]
where $I=2.66\times10^{-11}\,\mathrm{kg\cdot\,m^2}$, $\gamma=(1075\,\mathrm{s})^{-1}$, and the pseudo-magnetic field of axion $B_a=1\,\mathrm{fT}$. The thermal torque noise is modelled as Gaussian white noise with a one-sided PSD of $S_{\tau\tau}^{\mathrm{th}}=4k_BT_{\mathrm{eff}}I\gamma$, using $T_{\mathrm{eff}}=328\,\mathrm{K}$. Independent Gaussian readout noise with a one-sided angular PSD of $8.44\times10^{-15}\,\mathrm{rad^2/Hz}$ is added to the simulated displacement signal.

For each candidate axion frequency $f_a$, we select a $2000\,\mathrm{s}$ observation window centred on the resonance crossing, with $f_0(t)<f_a$ during the first $1000\,\mathrm{s}$ and $f_0(t)>f_a$ during the following $1000\,\mathrm{s}$. We compare the resulting one-sided angular-displacement PSD with that of an ideal sensor whose resonance frequency remains fixed at $f_a$. To suppress statistical fluctuations, 400 independent noise realizations are generated for each case, and the PSDs are averaged.

The axion-induced signal peak is obtained by subtracting the ensemble-averaged noise-only PSD from the corresponding signal-plus-noise PSD. At $f_a=155.42\,\mathrm{Hz}$, the background-subtracted peaks are $1.12\times10^{-9}$ and $1.05\times10^{-10}\,\mathrm{rad^2/Hz}$ for the drift-free and drifting sensors, respectively. And the simulated noise backgrounds at $155.42\,\mathrm{Hz}$ are $2.48\times10^{-13}$ and $2.62\times10^{-13}\,\mathrm{rad^2/Hz}$ with and without drift, respectively. The resulting signal retention factor is

\[
R_{\mathrm{PSD}}
=\frac{S_{\mathrm{sig,drift}}(f_a)}
{S_{\mathrm{sig,ideal}}(f_a)}
\simeq0.093.
\]

Similar results are obtained at $155.408\,\mathrm{Hz}$ and $155.434\,\mathrm{Hz}$, with retention factors of $0.093$ and $0.092$, respectively. These results indicate that frequency drift substantially reduces the coherent axion-signal peak in a conventional PSD analysis.

The projected axion–electron coupling sensitivity is corrected according to

\[
g_{ae,\mathrm{lim}}^{\mathrm{drift}}
=
g_{ae,\mathrm{lim}}^{\mathrm{ideal}}
\sqrt{
\frac{S_{\mathrm{noise,drift}}}
{S_{\mathrm{noise,ideal}}R_{\mathrm{PSD}}}
},
\]
where both sensitivities refer to the same $2000\,\mathrm{s}$ observation window. These values yield a correction factor of approximately $3.2$. This factor quantifies the degradation in projected coupling sensitivity caused by resonance-frequency drift under the assumed monochromatic signal model and PSD-based detection method.

\backmatter

\section*{Data availability}
Source data for all figures in the main text and extended data are openly available in the Zenodo repository at \url{https://doi.org/10.5281/zenodo.24651842}. All other data that support the plots within this article are available from the corresponding author upon reasonable request.

\section*{Code availability}
The numerical code that supports the plots within this paper is available from the corresponding authors upon reasonable request.


\section*{Acknowledgements}
This work was supported by the National Natural Science Foundation of China (Grants No. T2388102, No. 12604775), the Natural Science Foundation of Jiangsu Province (Grant No. BK20241255), Jiangsu Provincial Major Science and Technology Project (Grant No. BG2025010), and the Fundamental Research Funds for the Central Universities (Grant No. 14380254). We acknowledge support from Jiangsu Key Laboratory of Quantum Information Science and Technology, Nanjing University, China.

\section*{Author contributions}
All authors contributed to the development and writing of this paper. P.Y. and P.H. conceived the general idea. Y.S., and P.Y. designed and built the experimental setup. Y.S., K.T., D.L., Y.Y., R.D. performed the measurements. P.Y., L.W. and Y.S. performed the theoretical calculations. K.T., P.Y., P.H., D.L., and Y.S. wrote the manuscript. P.H., and P.Y. supervised the research.

\section*{Competing interests}
The authors declare no competing interests.

\section*{Additional information}

\bmhead*{Extended data} is available for this paper at \url{}.


\bmhead*{Correspondence and requests for materials} should be addressed to Peiran Yin or Pu Huang.


\bibliography{Article}

@article{PreviousWork,
  author  = {Sheng, Yuanji and Leng, Yingchun and Tian, Kenan and Li, Rui and Chen, Yiming and Long, Dingjiang and Chen, Siwen and He, Xuan and Yin, Peiran},
  title   = {Levitated milligram-scale ferromagnetic magnetometer at room temperature},
  journal = {Phys. Rev. Appl.},
  volume  = {25},
  number  = {2},
  pages   = {024090},
  year    = {2026},
  doi     = {10.1103/fnhb-bzqr}
}

@misc{Gao2025,
  author        = {Gao, Christina and He, Yuxuan
                   and Mo, Yubo and Yin, Peiran},
  title         = {Focusing the Axion Wind with
                   Ferrite Flux Concentrators},
  year          = {2025},
  eprint        = {2509.24553},
  archivePrefix = {arXiv},
  primaryClass  = {hep-ph},
  doi           = {10.48550/arXiv.2509.24553}
}

@article{Ji2026,
  author  = {Ji, Wei and Xu, Changhao and Qu, Guofeng and Budker, Dmitry},
  title   = {Levitated sensor for magnetometry in ambient environment},
  journal = {Science},
  volume  = {393},
  number  = {6811},
  pages   = {607--610},
  year    = {2026},
  doi     = {10.1126/science.adx1707}
}

@article{Mitchell2020,
  author  = {Mitchell, Morgan W. and {Palacios Alvarez}, Silvana},
  title   = {Colloquium: Quantum limits to the energy resolution of magnetic field sensors},
  journal = {Rev. Mod. Phys.},
  volume  = {92},
  number  = {2},
  pages   = {021001},
  year    = {2020},
  doi     = {10.1103/RevModPhys.92.021001}
}

@article{Boto2018,
  author  = {Boto, Elena and Holmes, Niall and Leggett, James and Roberts, Gillian and Shah, Vishal and Meyer, Sofie S. and {Duque Mu{\~n}oz}, Leonardo and Mullinger, Karen J. and Tierney, Tim M. and Bestmann, Sven and Barnes, Gareth R. and Bowtell, Richard and Brookes, Matthew J.},
  title   = {Moving magnetoencephalography towards real-world applications with a wearable system},
  journal = {Nature},
  volume  = {555},
  pages   = {657--661},
  year    = {2018},
  doi     = {10.1038/nature26147}
}

@article{NV-Ref,
  author  = {Zhao, Zhiyuan and Ye, Xiangyu and Xu, Shaoyi and Yu, Pei and Yang, Zhiping and Kong, Xi and Wang, Ya and Xie, Tianyu and Shi, Fazhan and Du, Jiangfeng},
  title   = {Sub-nanotesla sensitivity at the nanoscale with a single spin},
  journal = {Natl. Sci. Rev.},
  volume  = {10},
  number  = {12},
  pages   = {nwad100},
  year    = {2023},
  doi     = {10.1093/nsr/nwad100}
}

@article{OPM-Ref1,
  author  = {Dang, H. B. and Maloof, Adam C. and Romalis, Michael V.},
  title   = {Ultrahigh sensitivity magnetic field and magnetization measurements with an atomic magnetometer},
  journal = {Appl. Phys. Lett.},
  volume  = {97},
  number  = {15},
  pages   = {151110},
  year    = {2010},
  doi     = {10.1063/1.3491215}
}

@article{SQUID-Ref1,
  author  = {Schmelz, Matthias and Zakosarenko, Vyacheslav and Chwala, Andreas and Sch{\"o}nau, Thomas and Stolz, Ronny and Anders, Solveig and Linzen, Sven and Meyer, Hans-Georg},
  title   = {Thin-Film-Based Ultralow Noise {SQUID} Magnetometer},
  journal = {IEEE Trans. Appl. Supercond.},
  volume  = {26},
  number  = {5},
  pages   = {1600804},
  year    = {2016},
  doi     = {10.1109/TASC.2016.2530699}
}

@article{BEC-Ref,
  author  = {{Palacios Alvarez}, Silvana and G{\'o}mez, Pau and Coop, Simon and Zamora-Zamora, Roberto and Mazzinghi, Chiara and Mitchell, Morgan W.},
  title   = {Single-domain {Bose} condensate magnetometer achieves energy resolution per bandwidth below {$\hbar$}},
  journal = {Proc. Natl. Acad. Sci. U.S.A.},
  volume  = {119},
  number  = {6},
  pages   = {e2115339119},
  year    = {2022},
  doi     = {10.1073/pnas.2115339119}
}

@article{MLFM-Ref,
  author  = {Ahrens, Felix and Ji, Wei and Budker, Dmitry and Timberlake, Chris and Ulbricht, Hendrik and Vinante, Andrea},
  title   = {Levitated Ferromagnetic Magnetometer with Energy Resolution Well Below {$\hbar$}},
  journal = {Phys. Rev. Lett.},
  volume  = {134},
  number  = {11},
  pages   = {110801},
  year    = {2025},
  doi     = {10.1103/PhysRevLett.134.110801}
}

@article{RFNVD-ref,
  author  = {Lovchinsky, I. and Sushkov, A. O. and Urbach, E. and de Leon, N. P. and Choi, S. and De Greve, K. and Evans, R. and Gertner, R. and Bersin, E. and M{\"u}ller, C. and McGuinness, L. and Jelezko, F. and Walsworth, R. L. and Park, H. and Lukin, M. D.},
  title   = {Nuclear magnetic resonance detection and spectroscopy of single proteins using quantum logic},
  journal = {Science},
  volume  = {351},
  number  = {6275},
  pages   = {836--841},
  year    = {2016},
  doi     = {10.1126/science.aad8022}
}

@article{OPM-ref2,
  author  = {Griffith, W. Clark and Knappe, Svenja and Kitching, John},
  title   = {Femtotesla atomic magnetometry in a microfabricated vapor cell},
  journal = {Opt. Express},
  volume  = {18},
  number  = {26},
  pages   = {27167--27172},
  year    = {2010},
  doi     = {10.1364/OE.18.027167}
}

@article{SQUID-ref2,
  author  = {Cromar, M. W. and Carelli, P.},
  title   = {Low-noise tunnel junction {dc SQUID's}},
  journal = {Appl. Phys. Lett.},
  volume  = {38},
  number  = {9},
  pages   = {723--725},
  year    = {1981},
  doi     = {10.1063/1.92472}
}

@article{SQUID-ref3,
  author  = {Schmelz, M. and Zakosarenko, V. and Sch{\"o}nau, T. and Anders, S. and Linzen, S. and Stolz, R. and Meyer, H.-G.},
  title   = {Nearly quantum limited nano{SQUID}s based on cross-type {Nb/AlO$_x$/Nb} junctions},
  journal = {Supercond. Sci. Technol.},
  volume  = {30},
  number  = {1},
  pages   = {014001},
  year    = {2017},
  doi     = {10.1088/0953-2048/30/1/014001}
}

@article{Kornack2007,
  author  = {Kornack, T. W. and Smullin, S. J. and Lee, S.-K. and Romalis, M. V.},
  title   = {A low-noise ferrite magnetic shield},
  journal = {Appl. Phys. Lett.},
  volume  = {90},
  number  = {22},
  pages   = {223501},
  year    = {2007},
  doi     = {10.1063/1.2737357}
}

@article{Thiel2016,
  author  = {Thiel, L. and Rohner, D. and Ganzhorn, M. and Appel, P. and Neu, E. and M{\"u}ller, B. and Kleiner, R. and Koelle, D. and Maletinsky, P.},
  title   = {Quantitative nanoscale vortex imaging using a cryogenic quantum magnetometer},
  journal = {Nat. Nanotechnol.},
  volume  = {11},
  pages   = {677--681},
  year    = {2016},
  doi     = {10.1038/nnano.2016.63}
}

@article{Bison2009,
  author  = {Bison, G. and Castagna, N. and Hofer, A. and Knowles, P. and Schenker, J.-L. and Kasprzak, M. and Saudan, H. and Weis, A.},
  title   = {A room temperature 19-channel magnetic field mapping device for cardiac signals},
  journal = {Appl. Phys. Lett.},
  volume  = {95},
  number  = {17},
  pages   = {173701},
  year    = {2009},
  doi     = {10.1063/1.3255041}
}

@article{Wilczek1978,
  author  = {Wilczek, F.},
  title   = {Problem of Strong {$P$} and {$T$} Invariance in the Presence of Instantons},
  journal = {Phys. Rev. Lett.},
  volume  = {40},
  number  = {5},
  pages   = {279},
  year    = {1978},
  doi     = {10.1103/PhysRevLett.40.279}
}

@article{AxionWindRef,
  author  = {Graham, Peter W. and Rajendran, Surjeet},
  title   = {New observables for direct detection of axion dark matter},
  journal = {Phys. Rev. D},
  volume  = {88},
  number  = {3},
  pages   = {035023},
  year    = {2013},
  doi     = {10.1103/PhysRevD.88.035023}
}

@article{Kalia2024,
  author  = {Kalia, Saarik and Budker, Dmitry and Jackson Kimball, Derek F. and Ji, Wei and Liu, Zhen and Sushkov, Alexander O. and Timberlake, Chris and Ulbricht, Hendrik and Vinante, Andrea and Wang, Tao},
  title   = {Ultralight dark matter detection with levitated ferromagnets},
  journal = {Phys. Rev. D},
  volume  = {110},
  number  = {11},
  pages   = {115029},
  year    = {2024},
  doi     = {10.1103/PhysRevD.110.115029}
}

@article{Terrano2019,
  author  = {Terrano, W. A. and Adelberger, E. G. and Hagedorn, C. A. and Heckel, B. R.},
  title   = {Constraints on Axionlike Dark Matter with Masses Down to {$10^{-23}\,\mathrm{eV}/c^2$}},
  journal = {Phys. Rev. Lett.},
  volume  = {122},
  number  = {23},
  pages   = {231301},
  year    = {2019},
  doi     = {10.1103/PhysRevLett.122.231301}
}

@article{Bloch2020,
  author  = {Bloch, Itay M. and Hochberg, Yonit and Kuflik, Eric and Volansky, Tomer},
  title   = {Axion-like relics: new constraints from old comagnetometer data},
  journal = {J. High Energy Phys.},
  volume  = {2020},
  number  = {1},
  pages   = {167},
  year    = {2020},
  doi     = {10.1007/JHEP01(2020)167}
}

@article{Terrano2015,
  author  = {Terrano, W. A. and Adelberger, E. G.
             and Lee, J. G. and Heckel, B. R.},
  title   = {Short-Range, Spin-Dependent Interactions
             of Electrons: A Probe for Exotic
             Pseudo-Goldstone Bosons},
  journal = {Phys. Rev. Lett.},
  volume  = {115},
  pages   = {201801},
  year    = {2015},
  doi     = {10.1103/PhysRevLett.115.201801}
}

@article{Capozzi2020,
  author  = {Capozzi, Francesco and Raffelt, Georg},
  title   = {Axion and neutrino bounds improved with
             new calibrations of the tip of the
             red-giant branch using geometric
             distance determinations},
  journal = {Phys. Rev. D},
  volume  = {102},
  pages   = {083007},
  year    = {2020},
  doi     = {10.1103/PhysRevD.102.083007}
}

@article{Kang2026,
  author  = {Kang, Runqi and Zhang, Jian
             and Rong, Liangliang and Rong, Xing},
  title   = {Searching for Axion Dark Matter via
             Superconductor-Spin Hybrid Magnetometers},
  journal = {Phys. Rev. Lett.},
  volume  = {137},
  number  = {19},
  pages   = {191001},
  year    = {2026},
  doi     = {10.1103/t2qc-469r}
}

@article{Gavilan2025,
  author  = {Gavilan-Martin, Daniel and {\L}ukasiewicz, Grzegorz and Padniuk, Mikhail and Klinger, Emmanuel and Smolis, Magdalena and Figueroa, Nataniel L. and Jackson Kimball, Derek F. and Sushkov, Alexander O. and Pustelny, Szymon and Budker, Dmitry and Wickenbrock, Arne},
  title   = {Searching for dark matter with a spin-based interferometer},
  journal = {Nat. Commun.},
  volume  = {16},
  pages   = {4953},
  year    = {2025},
  doi     = {10.1038/s41467-025-60178-6}
}

@misc{Crescini2023,
  author        = {Crescini, Nicol{\`o}},
  title         = {The Fermionic Axion Interferometer},
  year          = {2023},
  eprint        = {2311.16364},
  archivePrefix = {arXiv},
  primaryClass  = {hep-ex},
  doi           = {10.48550/arXiv.2311.16364}
}

@Article{Jiang2021,
  author    = {Jiang, Min and Su, Haowen and Garcon, Antoine and Peng, Xinhua and Budker, Dmitry},
  journal   = {Nature Physics},
  title     = {Search for axion-like dark matter with spin-based amplifiers},
  year      = {2021},
  issn      = {1745-2481},
  month     = Nov,
  number    = {12},
  pages     = {1402--1407},
  volume    = {17},
  doi       = {10.1038/s41567-021-01392-z},
  publisher = {Springer Science and Business Media LLC},
}

@Article{Guo2026,
  author    = {Guo, Chang and Huang, Ying and Wang, Yuanhong and Su, Haowen and Jiang, Min and Peng, Xinhua},
  journal   = {Physical Review A},
  title     = {Achieving subfemtotesla signal amplification with hyperpolarized spins},
  year      = {2026},
  issn      = {2469-9934},
  month     = Mar,
  number    = {3},
  volume    = {113},
  doi       = {10.1103/gftj-knmq},
  publisher = {American Physical Society (APS)},
}

@Article{Kominis2003,
  author    = {Kominis, I. K. and Kornack, T. W. and Allred, J. C. and Romalis, M. V.},
  journal   = {Nature},
  title     = {A subfemtotesla multichannel atomic magnetometer},
  year      = {2003},
  issn      = {1476-4687},
  month     = Apr,
  number    = {6932},
  pages     = {596--599},
  volume    = {422},
  doi       = {10.1038/nature01484},
  publisher = {Springer Science and Business Media LLC},
}

@Article{Jiang2024,
  author    = {Jiang, Min and Su, Haowen and Chen, Yifan and Jiao, Man and Huang, Ying and Wang, Yuanhong and Rong, Xing and Peng, Xinhua and Du, Jiangfeng},
  journal   = {Reports on Progress in Physics},
  title     = {Searches for exotic spin-dependent interactions with spin sensors},
  year      = {2024},
  issn      = {1361-6633},
  month     = Dec,
  number    = {1},
  pages     = {016401},
  volume    = {88},
  doi       = {10.1088/1361-6633/ad99e6},
  publisher = {IOP Publishing},
}

@Article{Cong2025,
  author    = {Cong, Lei and Ji, Wei and Fadeev, Pavel and Ficek, Filip and Jiang, Min and Flambaum, Victor V. and Guan, Haosen and Jackson Kimball, Derek F. and Kozlov, Mikhail G. and Stadnik, Yevgeny V. and Budker, Dmitry},
  journal   = {Reviews of Modern Physics},
  title     = {Spin-dependent exotic interactions},
  year      = {2025},
  issn      = {1539-0756},
  month     = June,
  number    = {2},
  pages     = {025005},
  volume    = {97},
  doi       = {10.1103/revmodphys.97.025005},
  publisher = {American Physical Society (APS)},
}

@Article{Budker2007,
  author    = {Budker, Dmitry and Romalis, Michael},
  journal   = {Nature Physics},
  title     = {Optical magnetometry},
  year      = {2007},
  issn      = {1745-2481},
  month     = Apr,
  number    = {4},
  pages     = {227--234},
  volume    = {3},
  doi       = {10.1038/nphys566},
  publisher = {Springer Science and Business Media LLC},
}

@Article{Marchiori2021,
  author    = {Marchiori, Estefani and Ceccarelli, Lorenzo and Rossi, Nicola and Lorenzelli, Luca and Degen, Christian L. and Poggio, Martino},
  journal   = {Nature Reviews Physics},
  title     = {Nanoscale magnetic field imaging for 2D materials},
  year      = {2021},
  issn      = {2522-5820},
  month     = Oct,
  number    = {1},
  pages     = {49--60},
  volume    = {4},
  doi       = {10.1038/s42254-021-00380-9},
  publisher = {Springer Science and Business Media LLC},
}

@Article{Zhang2025,
  author    = {Zhang, H. and Peshcherenko, N. and Yang, Fazhi and Ward, T. Z. and Raghuvanshi, P. and Lindsay, L. and Felser, Claudia and Zhang, Yang and Yan, J.-Q. and Miao, H.},
  journal   = {Nature Physics},
  title     = {Measurement of phonon angular momentum},
  year      = {2025},
  issn      = {1745-2481},
  month     = July,
  number    = {9},
  pages     = {1387--1391},
  volume    = {21},
  doi       = {10.1038/s41567-025-02952-3},
  publisher = {Springer Science and Business Media LLC},
}

@Article{Vinante2021,
  author    = {Vinante, Andrea and Timberlake, Chris and Budker, Dmitry and Kimball, Derek F. Jackson and Sushkov, Alexander O. and Ulbricht, Hendrik},
  journal   = {Physical Review Letters},
  title     = {Surpassing the Energy Resolution Limit with Ferromagnetic Torque Sensors},
  year      = {2021},
  issn      = {1079-7114},
  month     = Aug,
  number    = {7},
  pages     = {070801},
  volume    = {127},
  doi       = {10.1103/physrevlett.127.070801},
  publisher = {American Physical Society (APS)},
}

@Article{Heng2025,
  author    = {Heng, Xing and Xu, Zitong and Huang, Xiaofei and Gong, Dinghui and Tian, Guoqing and Ji, Wei and Fang, Jiancheng and Budker, Dmitry and Wei, Kai},
  journal   = {Proceedings of the National Academy of Sciences},
  title     = {Search for a parity-violating long-range spin-dependent interaction},
  year      = {2025},
  issn      = {1091-6490},
  month     = Oct,
  number    = {41},
  volume    = {122},
  doi       = {10.1073/pnas.2512538122},
  publisher = {National Academy of Sciences},
}

@Article{Wu2023,
  author    = {Wu, Longhao and Lin, Shaochun and Kong, Xi and Wang, Mengqi and Zhou, Jingwei and Duan, Chang-Kui and Huang, Pu and Zhang, Liang and Du, Jiangfeng},
  journal   = {Proceedings of the National Academy of Sciences},
  title     = {A spin-mechanical quantum chip for exploring exotic interactions},
  year      = {2023},
  issn      = {1091-6490},
  month     = Aug,
  number    = {36},
  volume    = {120},
  doi       = {10.1073/pnas.2302145120},
  publisher = {National Academy of Sciences},
}

@Article{Lee2023,
  author    = {Lee, Junyi and Lisanti, Mariangela and Terrano, William A. and Romalis, Michael},
  journal   = {Physical Review X},
  title     = {Laboratory Constraints on the Neutron-Spin Coupling of feV-Scale Axions},
  year      = {2023},
  issn      = {2160-3308},
  month     = Mar,
  number    = {1},
  pages     = {011050},
  volume    = {13},
  doi       = {10.1103/physrevx.13.011050},
  publisher = {American Physical Society (APS)},
}

@Article{Storm2017,
  author    = {Storm, Jan-Hendrik and Hömmen, Peter and Drung, Dietmar and Körber, Rainer},
  journal   = {Applied Physics Letters},
  title     = {An ultra-sensitive and wideband magnetometer based on a superconducting quantum interference device},
  year      = {2017},
  issn      = {1077-3118},
  month     = Feb,
  number    = {7},
  volume    = {110},
  doi       = {10.1063/1.4976823},
  publisher = {AIP Publishing},
}

@Article{Gramolin2020,
  author    = {Gramolin, Alexander V. and Aybas, Deniz and Johnson, Dorian and Adam, Janos and Sushkov, Alexander O.},
  journal   = {Nature Physics},
  title     = {Search for axion-like dark matter with ferromagnets},
  year      = {2020},
  issn      = {1745-2481},
  month     = Aug,
  number    = {1},
  pages     = {79--84},
  volume    = {17},
  doi       = {10.1038/s41567-020-1006-6},
  publisher = {Springer Science and Business Media LLC},
}

@Article{JacksonKimball2016,
  author    = {Jackson Kimball, Derek F. and Sushkov, Alexander O. and Budker, Dmitry},
  journal   = {Physical Review Letters},
  title     = {Precessing Ferromagnetic Needle Magnetometer},
  year      = {2016},
  issn      = {1079-7114},
  month     = May,
  number    = {19},
  pages     = {190801},
  volume    = {116},
  doi       = {10.1103/physrevlett.116.190801},
  publisher = {American Physical Society (APS)},
}

@Article{Higgins2024,
  author    = {Higgins, Gerard and Kalia, Saarik and Liu, Zhen},
  journal   = {Physical Review D},
  title     = {Maglev for dark matter: Dark-photon and axion dark matter sensing with levitated superconductors},
  year      = {2024},
  issn      = {2470-0029},
  month     = Mar,
  number    = {5},
  pages     = {055024},
  volume    = {109},
  doi       = {10.1103/physrevd.109.055024},
  publisher = {American Physical Society (APS)},
}

\clearpage
\section*{Extended Data}

\setcounter{figure}{0}
\setcounter{table}{0}
\renewcommand{\figurename}{Extended Data Fig.}
\renewcommand{\tablename}{Extended Data Table}
\renewcommand{\theHfigure}{ED.\arabic{figure}}
\renewcommand{\theHtable}{ED.\arabic{table}}

\makeatletter




\begin{table*}[!htbp]
\caption{Experiment parameters and uncertainties.}
\label{tab:exp_params}
\centering
\resizebox{1\textwidth}{!}{
\begin{tabular}{ccccc}
\toprule
 & Description & Symbol & Value & Unit \\

\midrule
\multirow{8}{*}{Sensor parameters}
& \begin{tabular}[c]{@{}c@{}} levitated ferromagnet\\ (length \(\times\) width \(\times\) thick)\end{tabular} & \(l\times w\times t\) & \(21\times1\times1\)(each $ \pm0.02 $) & mm \\

& mass of the levitated ferromagnet & \(m\) & \(157.84\pm0.24\) & mg \\

& magnetization of the levitated ferromagnet & \(M\) & \(1.20\pm0.10\) & MA/m \\

& thick of the silicon mirror & \(t_{\mathrm{s}}\) & \(0.1\) & mm \\

& mass of the silicon mirror & \(m_{\mathrm{s}}\) & \(0.830\pm0.012\) & mg \\

& moment of inertia of the sensor & \(I\) & \( (2.66\pm0.08)\times10^{-11} \) & \( \text{kg}\cdot\text{m}^2 \) \\

& resonance frequency & \(\omega_0/2\pi\) & \( 155.42 \) & Hz \\

&mechanical dissipation& \(\gamma/2\pi\) & \( 1.5\times10^{-4} \) & \( \text{Hz} \) \\

& effective temperature& \( T_{\text{eff}} \) & \( 328\pm59 \) & K \\

& environment temperature& \( T_{\text{en}} \) & \( 303.14\pm0.03 \) & K \\
\midrule
\multirow{3}{*}{Measurement}

& distance between the sensor and the detector & \(h\) & \(0.38\pm0.01\) & m \\

& displacement response in the \(x\) direction & \(\mathrm{d}V_{\mathrm{diff},x}/\mathrm{d}x\) & \(1445\pm13\) & V/m \\

& displacement response in the \(y\) direction & \(\mathrm{d}V_{\mathrm{diff},y}/\mathrm{d}y\) & \(1749\pm 17\) & V/m \\

& mean-square angular displacement & \( \langle \theta^2 \rangle \)&\( (1.78\pm0.31)\times10^{-16} \)&\( \text{rad} ^2\) \\

&magnetic-field sensitivity of sensor& \( \sqrt{S_{BB}} \)&\( 0.84\pm0.11 \)&\( \text{fT}/\sqrt{\text{Hz}} \) \\
\hline

\end{tabular}
}
\vspace{4pt}
\begin{minipage}{0.95\textwidth}
\footnotesize
\raggedright
Uncertainties are \(1\sigma\): standard deviations for repeated measurements and standard errors for fitted parameters. The dimensions \(l\), \(w\) and \(t\) were measured with a vernier caliper (resolution \(0.02\)~mm); the masses \(m\) and \(m_s\) are the mean \(\pm\) standard deviation of repeated measurements; the magnetization \(M\) and its uncertainty were obtained from the linear fit of \(B/I\) in Methods (\hyperref[meth:remanence]{Remanence measurement}); the moment of inertia \(I\) was calculated from the magnet and silicon parameters, with the uncertainty propagated from the dimensional and mass uncertainties; the resonance frequency \(\omega_0/2\pi\) is the eigenfrequency of the sensor; the mechanical dissipation \(\gamma\) and its uncertainty were obtained from a linear fit; the effective temperature \(T_{\rm eff}\) was obtained from the photovoltage PSD, with the uncertainty including both statistical component of 56~K and systematic component of 20~K; the environment temperature \(T_{\rm en}\) was measured with a thermometer on the vacuum chamber, and its uncertainty indicates the temperature variation during the measurement; the distance \(h\) is the mean \(\pm\) standard deviation of repeated measurements; the displacement responses $ dV_{\text{diff},x}/dx $ and $ dV_{\text{diff},y}/dy $ were obtained from linear fits, with uncertainties given by the standard errors of the fits;\(\sqrt{S_{BB}}\) is obtained by the effective temperature, and its uncertainty is the combined standard uncertainty.
\end{minipage}
\end{table*}

\makeatother

\begin{figure}[htbp]
    \centering
    \includegraphics[width=0.95\linewidth]{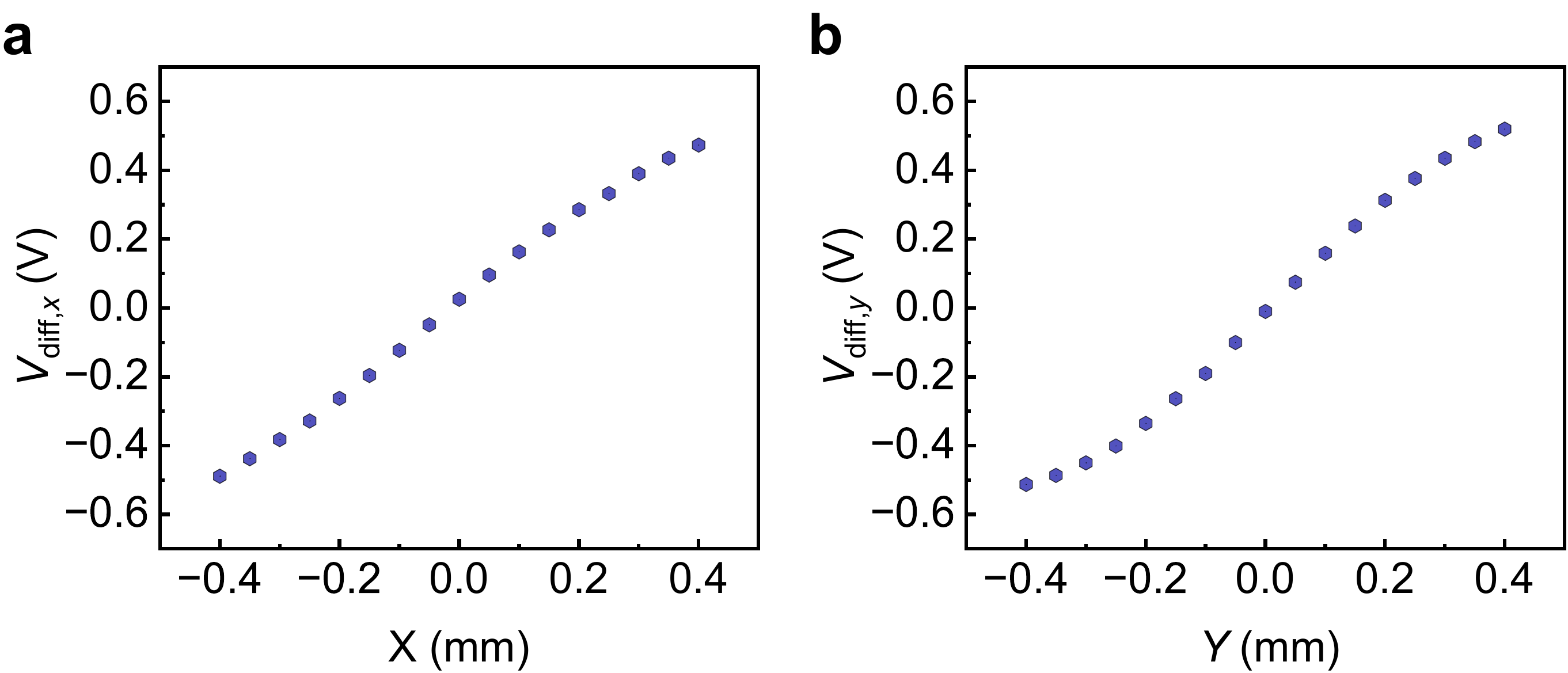}
    \caption{Conversion from photovoltage to displacement of the reflected light spot. (a) The measured response curve of voltage to displacement of the reflected light spot in the $ x $ direction. (b) The measured response curve of voltage to displacement of the reflected light spot in the $ y $ direction. }
    \label{fig:ed_optical}
\end{figure}

\begin{figure}[htbp]
    \centering
    \includegraphics[width=0.9\linewidth]{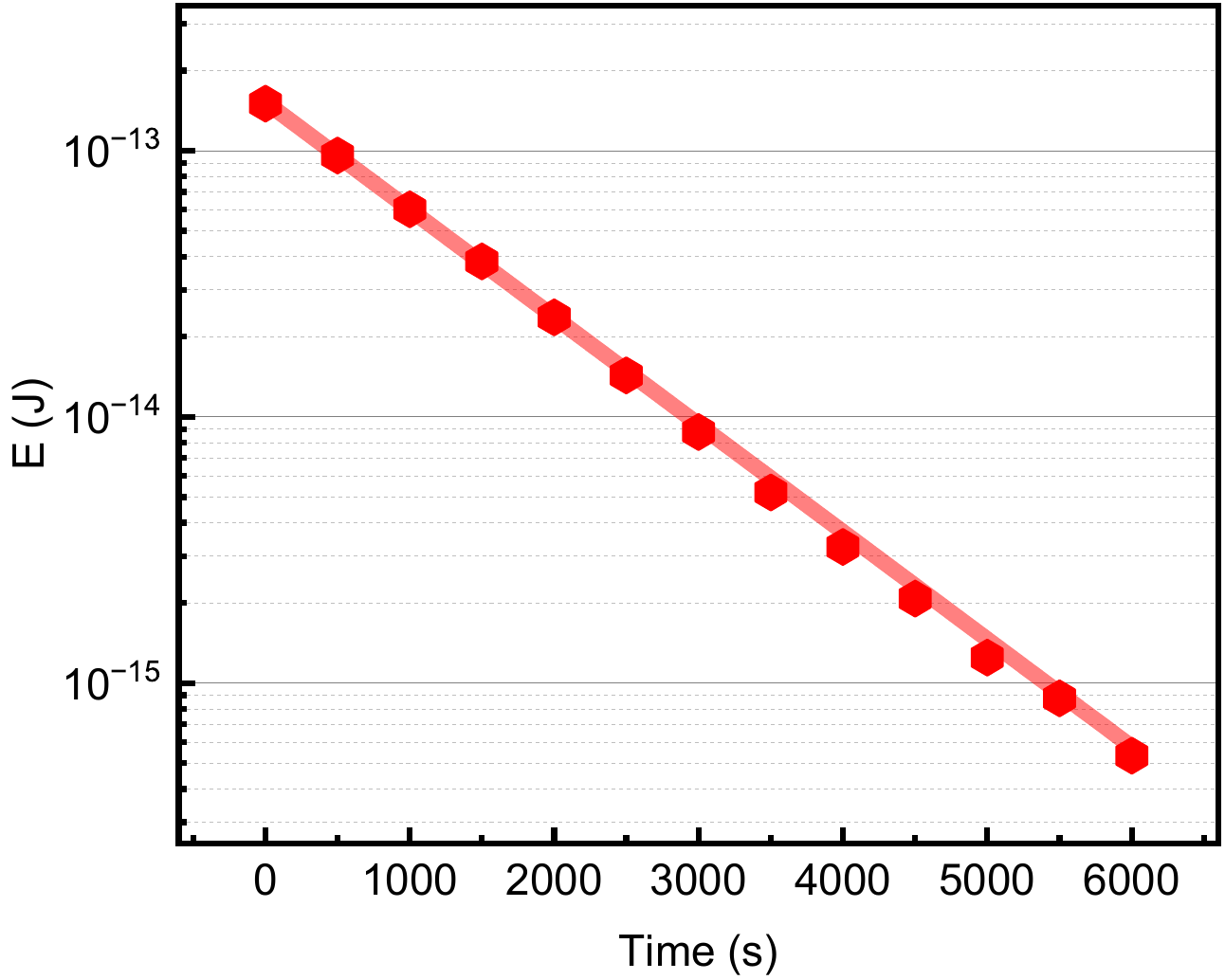}
    \caption{
    Ringdown measurement of the librational energy decay. The snesor is excited at its $155.42\,\mathrm{Hz}$ resonance by a magnetic field from an electromagnet and then allowed to decay freely; The red points show the average rotational kinetic energy, $E=\frac{1}{2}I\omega_0^2\langle\theta^2\rangle$, where $\langle\theta^2\rangle=\int S_{\theta\theta}(f)\,\mathrm{d}f$ over the resonance. The red curve is an exponential fit, $E(t)=E_0\exp(-t/\tau_E)$, yielding an energy decay time $\tau_E=1075\,\mathrm{s}$ (mechanical dissipation rate $\gamma=1/\tau_E=9.3\times10^{-4}\,\mathrm{s^{-1}}$).
    }
    \label{fig:ed_ringdown}
\end{figure}

\begin{figure}[htbp]
    \centering
    \includegraphics[width=0.95\linewidth]{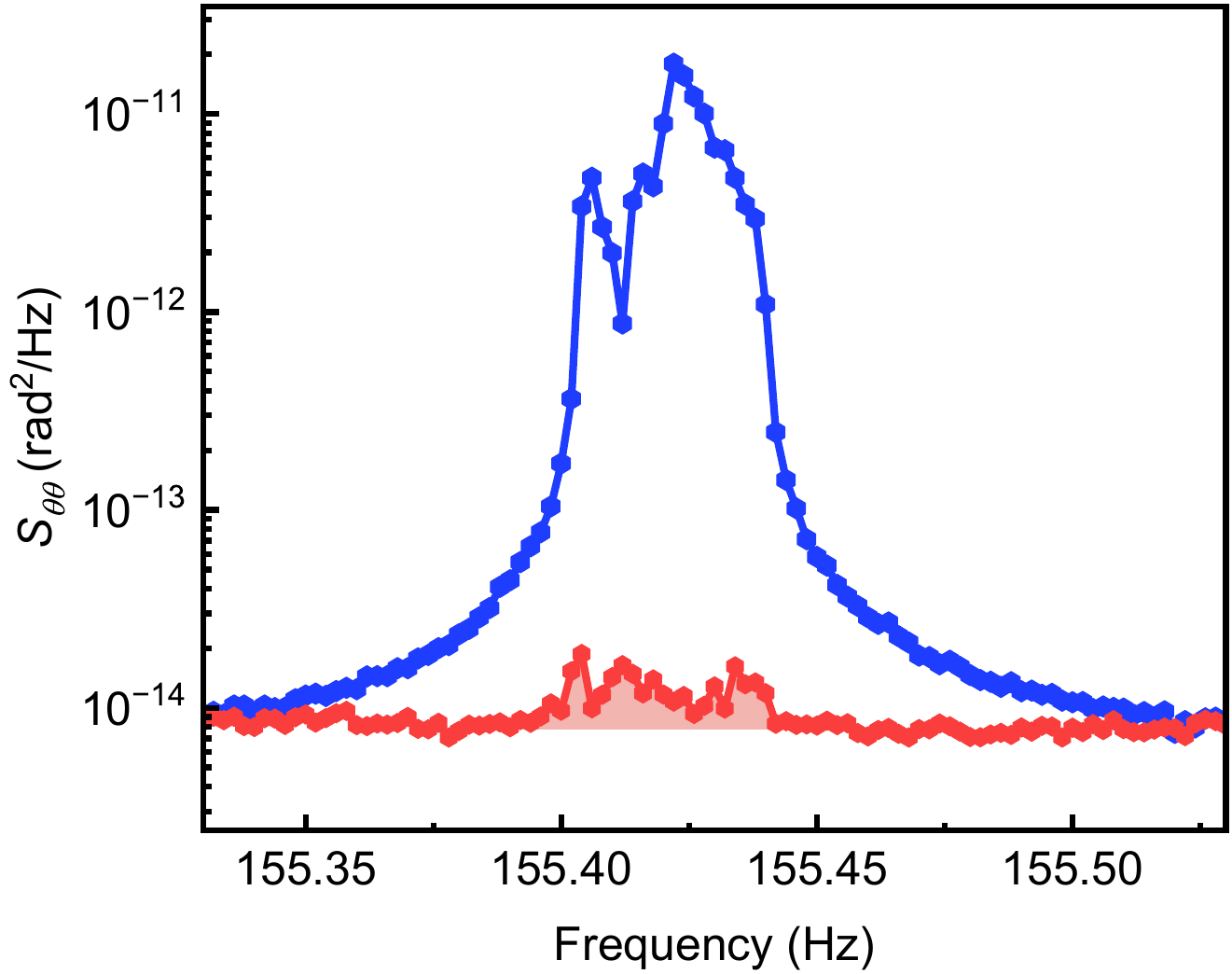}
    \caption{Calibration of the magnetic-field sensitivity. Angular-displacement PSDs measured with the calibration field off (red) and on (blue). The red curve is the same as the red curve in Fig.~2(a); the blue curve is the average of 200 PSDs of $500\,\mathrm{s}$ sub-records recorded over $10^5\,\mathrm{s}$ with a broadband ($152$--$162\,\mathrm{Hz}$) calibration field. Shaded areas: resonance peaks of the unexcited spectrum, shown for comparison.}
    \label{fig:ed_field}
\end{figure}

\begin{figure}[htbp]
\centering
\includegraphics[width=0.95\columnwidth]{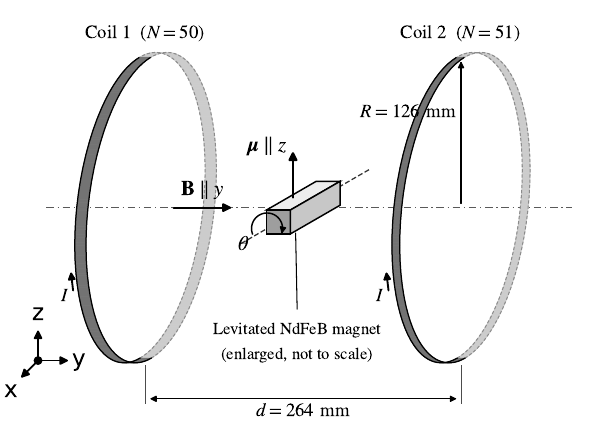}
\caption{Schematic of the remanence measurement. Two coaxial coils
(\(N=50\) and \(N=51\); \(R=126\)~mm; \(d=264\)~mm) carry a current \(I\) and produce an approximately uniform field \(\mathbf{B}\parallel y\). The field torques the levitated NdFeB magnet (\(\boldsymbol{\mu}\parallel z\); enlarged, not to scale) by \(\theta\) about the \(x\) axis.}
\label{fig:appB_apparatus}
\end{figure}

\end{document}